\documentclass{scrartcl}
\usepackage[dvipsnames]{xcolor}
\usepackage[kerning]{microtype}
\usepackage[
    colorlinks=true,
    linkcolor=blue,
    citecolor=blue,
    urlcolor=blue
]{hyperref}
\usepackage{amsmath,amssymb,amsthm}
\usepackage[nameinlink,noabbrev,capitalize]{cleveref}
\usepackage{thmtools,thm-restate,enumitem,mathtools}

\makeatletter
\newcounter{property}

\crefname{property}{Property}{Properties}
\Crefname{property}{Property}{Properties}

\newcommand{\propertylabel}[2]{%
  \renewcommand{\theproperty}{#1}%
  \refstepcounter{property}%
  \label[property]{#2}%
}

\if@cref@capitalise
\crefname{case}{Case}{Cases}
\crefname{step}{Step}{Steps}
\crefname{requirement}{Req.}{Reqs}
\else
\crefname{case}{case}{cases}
\crefname{step}{step}{steps}
\crefname{requirement}{req.}{reqs}
\fi
\makeatother

\newtheorem{theorem}{Theorem}
\newtheorem{theorem*}{Theorem}
\newtheorem{lemma}{Lemma}

\newtheorem*{claim*}{Claim}

\newtheorem{corollary}{Corollary}
\theoremstyle{definition}
\newtheorem{claim}{Claim}

\newtheorem*{subroutine*}{Subroutine}

\long\def\hrnote #1{{\color{PineGreen}[\textbf{HR}:~#1]}}

\def\hrnoteignore #1{{\color{Magenta}}}
\def\U_#1{U_{\!#1}}
\def\W_#1{W_{\!#1}}

\newcommand{\X}{\mathcal{X}}
\newcommand{\Y}{\mathcal{Y}}
\newcommand{\cT}{\mathcal{T}}
\newcommand{\capc}{\operatorname{cap}}
\newcommand{\tO}{\tilde{O}}
\newcommand{\OO}{\tilde{O}}
\newcommand{\mb}[1]{\mathbf{#1}}
\def\v #1{\mb{#1}}

\DeclareMathOperator{\polylog}{polylog}
\DeclareMathOperator{\vol}{vol}

\newcommand{\algPC}{\hyperref[alg:part-cluster]{\textnormal{\textsc{PartitionCluster}}}}
\newcommand{\algSC}{\hyperref[alg:split-cluster]{\textnormal{\textsc{SplitCluster}}}}
\newcommand{\algCH}{\hyperref[alg:construct-hierarchy]{\textnormal{\textsc{Con\-struct\-Hi\-er\-ar\-chy}}}}
\def\tO{\tilde{O}}

\begin{document}
\title{Optimal Hierarchical Congestion Approximation and Improved Constructions}
\author{
Monika Henzinger\thanks{Institute of Science and Technology Austria (ISTA), Klosterneuburg, Austria}
\and
Robin Münk\thanks{Technical University of Munich, Germany}
\and
Harald Räcke\footnotemark[2]
\and
Da Wei Zheng\footnotemark[1]
}

\date{}

\makeatletter
\renewcommand{\@fnsymbol}[1]{\@arabic{#1}}
\makeatother
\maketitle

\begin{abstract}
Given an undirected capacitated graph $G$ a hierarchical congestion
approximator of $G$ is a sparse representation of $G$, namely a laminar family
of cuts of $G$, that approximates the cut structure of $G$: It can be used to
approximate the congestion required to route any demand in $G$. If the demands
are restricted to be single-commodity demands, the laminar family is also
called \textit{tree-cut sparsifier} as it can be used to approximate all cuts
in $G$.

A lower bound of $\Omega(\log n)$ on the approximation ratio (called
\textit{quality}) of any tree cut sparsifier is known, and it was an open
question whether a tree cut sparsifier of quality $O(\log n)$ exists. We
present the first algorithm to achieve quality $O(\log n)$. We also show how to
compute a tree cut sparsifier of a quality $O(\log^{3/2}n)$ in time
$O(m^{1+\varepsilon})$ for any $\varepsilon>0$ and of quality $O(\log^2n)$ in
near-linear time. Our algorithm is a quite simple top-down construction.
\end{abstract}

\subsection*{AI Methodology} 
The authors asked the question to GPT-6 Astra on November 5th 2026 using a
custom research harness \url{https://github.com/Zhengdw/research-bench-public}.
Astra gave the initial potential argument that gave the $O(\log n)$ quality
hierarchical congestion approximator. The authors devised the
nearly/almost-linear time algorithms. Significant effort was made by the
authors to understand, simplify, and explain the results into the version
presented here. The authors wrote this paper with minimal AI assistance, using
AI for editing and polishing. 

\section{Introduction}
How well can a single tree approximate the congestion required to route
arbitrary demands in an undirected capacitated graph? This question has been
studied both for multicommodity flows, where the demand specifies how much flow
to send between each pair of vertices, and for single-commodity flows, where
the demand specifies only the net supply (which can be negative) at each
vertex. In either case we seek a capacitated tree whose leaves correspond to
the vertices of the graph and whose cuts can be used to approximate the minimum
congestion simultaneously for all demands. Such a tree is called a
\emph{hierarchical congestion approximator}.

Since the work of R\"acke~\cite{Rae02} on multicommodity flows, hierarchical
congestion approximators have found applications in oblivious routing, online
routing, network design, graph partitioning, and distributed
routing~\cite{HHR03, KPS11, BFK+11, KKM12, HMR26a}. The single-commodity
version, equivalently known as a \emph{tree cut sparsifier}, has also played an
important role in the development of fast algorithms for maximum flow and in
dynamic graph algorithms~\cite{RS14, RST14, Pen16, GRST21}.

For many applications it suffices to approximate the graph by a distribution
over trees. R\"acke~\cite{Rae08} showed that one can achieve an approximation
guarantee of $O(\log n)$ in this setting. For some applications, however, the
best known algorithms rely on a \emph{single} tree that approximates all cuts
simultaneously. To see why this distinction matters, consider min-max graph
partitioning~\cite{BFK+11}. Here given a parameter $k$ the objective is to
partition the vertex set into $k$ pieces while minimizing the maximum capacity
incident to any piece. Even if the expected capacity of each of the $k$ cuts of
an optimal partition increases by at most a logarithmic factor, a different cut
may be expensive in each tree if given a collection of trees. Thus no
individual tree in the collection can be used to find the optimal partition. A
single tree cut sparsifier, however, can be used to approximate the optimal
partition directly.

In this work we study the single-commodity problem. R\"acke and
Shah~\cite{RS14} obtained a polynomial-time construction of quality
$O(\log^{3/2} n\log\log n)$, where the quality measures the worst-case
approximation factor over all demands. Henzinger, M\"unk and
R\"acke~\cite{HMR26a} and, independently, Agassy, Dorfman and
Kaplan~\cite{ADK26} gave near-linear time constructions of quality
$O(\log^2 n\log\log n)$. This was improved by Henzinger, M\"unk and
R\"acke~\cite{HMR26b} to $O(\log^{3/2} n\log\log n)$ in time
$O(m^{1+\varepsilon})$ for any $\varepsilon > 0$. On the other hand, there are
graphs for which every hierarchical congestion approximator has quality
$\Omega(\log n)$~\cite{HMR26a}. This raises a basic question even if we
disregard the running time of the construction. Does every graph admit a
hierarchical congestion approximator of quality $O(\log n)$?

\paragraph{Our result.}
We answer this question in the affirmative. More generally, we show how the
quality of the hierarchy depends on the approximation guarantee $\bar q$ of a
sparsest cut oracle used in its construction.

\begin{theorem}[Main theorem]
Given a $\bar q$-approximate sparsest cut oracle, we can construct a
(single-commodity) hierarchical congestion approximator of quality
$O(\bar q\log n)$.
\end{theorem}

With an exact sparsest cut oracle, we obtain the optimal worst-case quality
$O(\log n)$, which implies the following corollary.
\begin{corollary}
Every undirected graph admits a tree cut sparsifier of quality $O(\log n)$.
\end{corollary}

The running time depends on the choice of the sparsest cut oracle. Using the
oracles of Henzinger, M\"unk and R\"acke~\cite{HMR26b} with the required
balance guarantees, we obtain the following bounds for a graph with $m$ edges.
\begin{itemize}
\item For any fixed $\varepsilon>0$, an oracle with $\bar q=O(\sqrt{\log n})$
gives a tree cut sparsifier of quality $O(\log^{3/2} n)$ in expected time
$O(m^{1+\varepsilon})$.
\item An oracle with $\bar q=O(\log n)$ gives a tree cut sparsifier of quality $O(\log^2 n)$ in expected time $\tilde O(m)$.
\end{itemize}
In both regimes this improves the quality by a factor of $\log\log n$
over the corresponding bounds in~\cite{HMR26b}.

\section{Preliminaries}
Throughout the paper, we use $\mathbf{1}[P]$ to denote the
indicator of a predicate $P$, which equals $1$ if $P$ holds
and $0$ otherwise.

\paragraph{Graphs, cuts, etc.}
Let $G=(V,E,c)$ be an undirected, connected graph with positive integral edge
capacities. We use $n=|V|$ to denote the number of vertices in $G$ and $M$ to
denote the sum of all edges capacities. We assume that $M$ is polynomially
bounded in $n$.

A \emph{profile} is a nonnegative vertex weight function
$p:V\to\mathbb{R}_{\ge 0}$. We extend a profile additively to subsets of
vertices by $p(X):=\sum_{v\in X}p(v)$. For an edge set $F\subseteq E$, let
$\operatorname{cap}_F$ denote the profile induced by the capacity of the edges
in $F$, i.e., $\operatorname{cap}_F(v):= \sum_{e\in F,v\in e}c(e)$.

For $X,Y\subseteq V$, let $E[X,Y]$ denote the set of edges with one endpoint
in $X$ and the other in $Y$.
For $S\subseteq V$, let
$\delta(S):=E[S,V\setminus S]$ denote the set of edges leaving $S$.
For a partition $\mathcal Y=\{Y_1,\ldots,Y_k\}$ of $S$ into nonempty,
pairwise disjoint subsets, we use $\delta(\mathcal Y)$ to denote the set of
edges leaving one of the subsets $Y_i$, i.e., 
$\delta(\mathcal Y):=\bigcup_{i=1}^k\delta(Y_i)$ 
($\delta(\mathcal Y)$ is \emph{not} a multi-set).
For $A\subseteq V$,
we define the \emph{cut profile} of $A$ by
$\operatorname{cut}_A:=\operatorname{cap}_{\delta(A)}$,
and the \emph{degree profile} $\vol:=\operatorname{cap}_{E}$. Note
that $\vol(V)=M$.

We say that a set $S$ is $\gamma$-expanding w.r.t.\ the profile $p$ if
$\operatorname{cap}(U,S\setminus U) \ge \gamma\cdot\min\{p(U),p(S\setminus
U)\}$ holds for any subset $U\subset S$.

\paragraph{Sparsest Cut Oracles.}
We use the notion of a sparsest cut oracle with balance guarantees
from~\cite{HMR26a}. Given a graph $G=(V,E,c)$, a profile $p$, and a parameter
$0<\phi<1$, a $(\bar q,\beta)$-approximate sparsest cut oracle returns a
possibly empty set $R\subseteq V$ with $p(R)\leq p(V)/2$ satisfying the
following properties:
\begin{enumerate}
    \item $\operatorname{cap}(R,V\setminus R)
          \leq \phi p(R)$.
    \item If $p(R)\leq\beta p(V)$, then $G[V\setminus R]$ is
          $\phi/\bar q$-expanding with respect to $p$.
\end{enumerate}
For randomized oracles, these guarantees hold with high probability. There is
an efficient implementation for such oracles with polylogarithmic balance
guarantee that allows for an explicit trade-off between approximation quality
and running time.

\begin{theorem}[\cite{HMR26b}]\label{lemma:spx-better}
Given is a graph $G=(V,E,c)$ with $n = |V|$ and $m=\deg(V)$, and a profile $p$.
There are constants $c_1, c_2 > 0$ such that for every
$\kappa \in [c_1 / \log n, \, c_2]$ there is a $(\bar q, \beta)$-approximate
sparsest cut oracle with $\bar q = O(\sqrt{(\log n) / \kappa}$ and
$\beta = \Theta(1/\log^5 n)$ that runs in expected time
$\OO (m + n^{1+\kappa})$.
\end{theorem}

Note that we need the balance condition only to obtain a close-to-linear
running time. If we instead use a standard approximate solver for
vertex-weighted sparsest cut the number of iterations becomes polynomial.

\paragraph{Hierarchical Decompositions.}
A \emph{hierarchical decomposition} of $V$ is a laminar family of $V$, which
induces a rooted, capacitated tree $T$ whose nodes \textit{represent} nonempty
subsets of $V$, called \emph{clusters}. Note that there could be multiple nodes
in $T$ that represent the same cluster. The root of $T$ is $V$, the leaves are
the singleton clusters, and for every non-leaf cluster $S$, its children form a
partition of $S$. Identifying each singleton cluster $\{v\}$ with $v$, the
leaves of $T$ are precisely the vertices of $V$.

For a cluster $S$ in the hierarchy we refer to $\operatorname{cap}_{\delta(S)}$
as the \emph{boundary profile} of $S$ and also denote it with $b_S$. For a
non-leaf cluster with child set $\mathcal Y=(Y_1,\dots,Y_k)$ we refer to
$p_S:=\operatorname{cap}_{\delta(\mathcal Y)}$ as the \emph{partition profile}
of $S$. For each non-root cluster $S$ we assign the edge connecting $S$ to its
parent $P$ the capacity $b_S(S)$.

We extend all definitions concerning subsets of $V$ to nodes of $T$ by applying
it to the cluster represented by the node.

\paragraph{Flows.} A \emph{demand} or \emph{demand function} is a vertex weight
function $d:V \rightarrow \mathbb{R}$ such that $\sum_{v \in V} d(v) = 0.$ { A
  flow $f:V \times V \rightarrow \mathbb{R}$ satisfies $f(u,v) = -f(v,u)$ for
  all $u,v \in V$ and $f(u,v) =0$ for all pairs $(u,v) \not\in E$. A flow is
  \emph{feasible} if $\capc(u,v)\ge |f(u,v)|$ for all $(u,v) \in E$. If
  $f(u,v) >0$ then we say that \emph{flow mass is routed from $u$ to $v$}. For
  each vertex $u \in V$ the \emph{net-flow out of $u$} is
  $f(u) = \sum_{v \in V} f(u,v)$, i.e., the total flow mass routed from $u$ to
  its neighbors in $G$ minus the total flow mass routed from its neighbors to
  $u$.} The \emph{net-flow into $u$} is $-f(u)$.

A flow \emph{routes a demand} $d$ if the net-flow out of each vertex $v$ is
$d(v) \in \mathbb{R}$ (which might be negative in which case the net-flow into
$v$ is positive). For $S \subseteq V$, a flow within an induced sub-graph
$G[S]$ routes $d:V\rightarrow\mathbb{R}$ if the net-flow out of each vertex $v$
is $d(v)$ and $d(v) = 0$ for all $v \not\in S$.

Given two non-negative vertex weight functions
$\mb{s},\mb{t}: V\rightarrow\mathbb{R}$ with
$\sum_v \v{s}(v) = \sum_v \v{t}(v)$, we say that a flow $f$ is an
$(\mb{s},\mb{t})$-flow if it routes the demand $\mb{s}-\mb{t}$. If
$|f(u,v)| \le c \cdot \capc(u,v)$ for all $u,v \in V$, then $f$ has \emph
{congestion $c$}. If $c=1$, then $f$ is feasible.

\paragraph{\mathversion{bold}$\gamma$-Border Routability.\mathversion{normal}}
For the construction of the hierarchy we will use the concept of border
routability introduced in \cite{HMR26a}. Given a set $S\subseteq V$ and a
subset $U \subseteq S$, we say that a cut $E(U,S\setminus U)$ is
\emph{$\gamma$-border-routable through $U$}, if for any
$|\v{s}| \le \operatorname{cap}_{E(U,S \setminus U)}$ there exists a
$|\v{t}| \le\operatorname{cap}_{E(U,V \setminus S)}/\gamma$ and an
$(\v{s},\v{t})$-flow $f$ in $G[U]$ with congestion $2$. Note that for
$\gamma' <\gamma$, $\gamma$-border-routability implies
$\gamma'$-border-routability.

We actually use the following equivalent version.

\begin{claim}
Let $W=S\setminus U$. $E(U,S\setminus U)$ is 
\emph{$\gamma$-border-routable} iff for any set 
$Z\subseteq U$
\[
\operatorname{cap}(Z,W) \le 2\operatorname{cap}(U,U\setminus Z)+
b_S(Z)/\gamma\enspace.
\]
\end{claim}
\begin{proof}
Assume first that $E(U,S\setminus U)$ is $\gamma$-border-routable through $U$
and let $f$ be the congestion-2 $(\v{s},\v{t})$-flow in $G[S]$ with
$|\v{s}| = \operatorname{cap}_{E(U,S \setminus U)}$ and
$|\v{t}| \le \operatorname{cap}_{E(U,V \setminus S)}/\gamma$. Fix a set
$Z\subseteq U$. Observe that $\operatorname{cap}(Z,W)$ supply of $f$ originates
in $Z$ and at most $b_S(Z)/\gamma$ can be absorbed by nodes in $Z$. Therefore,
$\operatorname{cap}(Z,W)-b_S(Z)/\gamma$ flow has to cross the cut
$E(Z,U\setminus Z)$. For this to be possible with congestion at most $2$ we
require
$2\operatorname{cap}(Z,U\setminus Z)\ge\operatorname{cap}(Z,W)-b_S(Z)/\gamma$.

To show the other direction, note that if all cuts $Z \subseteq U$ fulfill the
condition
$\operatorname{cap}(Z,W) \le 2\operatorname{cap}(Z,U\setminus Z)+
b_S(Z)/\gamma$, then, by the max-flow-min-cut theorem, any $(\v{s},\v{t})$-flow
with $|\v{s}| = \operatorname{cap}_{E(U,S \setminus U)}$ and
$|\v{t}| \le \operatorname{cap}_{E(U,V \setminus S)}/\gamma$ is
$\gamma$-routable with congestion 2 in $G[U]$.
\end{proof}

\paragraph{Congestion Approximators.}
For $A \subseteq V$, let $\operatorname{mincut}_T(A)$ denote the minimum
capacity of a set of edges in $T$ whose removal separates every vertex in $A$
from every vertex in $V \setminus A$. For the trees defined above, it is well
known that
\( \operatorname{cap}(A,V \setminus A) \leq \operatorname{mincut}_T(A) \) for
every $A \subseteq V$ 
We say that $T$ is a \emph{congestion approximator of
  quality $\gamma$} if, in addition,
\[
    \operatorname{mincut}_T(A)
    \leq \gamma\,\operatorname{cap}(A,V \setminus A)
\]
for every $A \subseteq V$. Thus, the main challenge in proving the quality of a
congestion approximator is this second inequality.

To prove this inequality, we use a labeling argument inspired by the analysis
of Feige and Krauthgamer for minimum bisection~\cite{FK02}. A \emph{labeling}
of $T$ is a map $\ell \colon V(T) \to \{0,1\}$. For a fixed set
$A \subseteq V$, we say that $\ell$ is \emph{feasible for $A$} if for every
leaf $v\in V$: $\ell(v) = \mathbf{1}[v \in A]$. We define the \emph{cost of a
  labeling} as the total capacity of the tree edges whose endpoints receive
different labels,
\[
    \operatorname{cost}_{\ell}(T)
    := \sum_{\{S,P\} \in E(T)}
    b_S(S)\,\mathbf{1}[\ell(S) \neq \ell(P)]\enspace,
\]
where $P$ is the parent of $S$. The edges whose endpoints receive different
labels separate $A$ from $V \setminus A$, and hence every feasible labeling
satisfies $\operatorname{mincut}_T(A)\leq \operatorname{cost}_{\ell}(T)$.

Thus, instead of reasoning directly about a minimum cut in $T$, it suffices to
construct a feasible labeling whose cost can be bounded in terms of
$\operatorname{cap}(A,V \setminus A)$.

\section{The Hierarchical Decomposition} \label{sec:decomp} The hierarchical
decomposition that we will construct in \cref{sec:algo} has the following
structure. It distinguishes between two types of non-leaf clusters:
\emph{expansion nodes} and \emph{binary nodes}. An expansion node may have an
arbitrary number of children, while a binary node has exactly two. If $S$ is a
binary node, we denote its children by $U$ and $W$, where $U$ denotes the
smaller child, so $|U| \leq |S|/2$. Associated with every binary node $S$ is an
expansion parameter $r_S \leq 1/\kappa_r$, where $\kappa_r$ is a sufficiently
large absolute constant.

The hierarchy and its clusters fulfill the following properties, where
$q:=1000\bar{q}$ and $\bar{q}$ is the approximation guarantee of a sparsest cut
oracle used in the construction of the hierarchy.

\medskip
\noindent
\textbf{Expansion nodes:}
\begin{itemize}[label={}, leftmargin=2em]
    \item \textbf{Property A1.}\propertylabel{A1}{property:A1}
    Every expansion node $S$ has expansion
    $\lambda_S = \Omega(1/q)$ with respect to its partition profile $p_S$.
    More precisely, for every $X \subseteq V$,
    \[  \tfrac{1}{2}\operatorname{cut}_X(S)\ge
        \operatorname{cap}(S\cap X,S \setminus X)
        \geq
        \lambda_S \min\{p_S(S\cap X),p_S(S \setminus X)\}.
    \]

    \item \textbf{Property A2.}\propertylabel{A2}{property:A2}
    Every root-to-leaf path in the hierarchy contains at most
    $O(\log n)$ expansion nodes.
\end{itemize}

\noindent
\textbf{Binary nodes:}
\begin{itemize}[label={}, leftmargin=2em]
\item\textbf{Property B1.}\propertylabel{B1}{property:B1} For every binary node
$S=U\uplus W$, the cut $(U,W)$ is $(1/r_S)$-border-routable through $U$ with
congestion $2$ in the terminology
of~\href{https://arxiv.org/pdf/2511.03716}{[HMR26a]}, i.e., for every
$Z \subseteq U$,
    \[
        \operatorname{cap}(Z,W)
        \leq
        2\operatorname{cap}(Z,U \setminus Z) + r_S b_S(Z).
    \]

    \item\textbf{Property B2.}\propertylabel{B2}{property:B2}
    Every binary node $S$ has reasonable expansion with respect to its
    boundary profile $b_S$. More precisely, for every $X \subseteq V$,
    \[ \tfrac{1}{2}\operatorname{cut}_X(S)\ge \operatorname{cap}(S\cap X,S
    \setminus X) \geq \frac{r_S}{2q} \min\{b_S(S\cap X),b_S(S \setminus X)\}.
    \]
\end{itemize}

\medskip\noindent Traditionally, hierarchical congestion approximators have
been analyzed by treating every node as an expansion node. In our notation, the
resulting bound on the quality of the hierarchy is
$\max_P \sum_{S\in P} O(1/\lambda_S)$, where $P$ ranges over all
root-to-leaf~paths.

The hierarchy constructed by R\"acke~\cite{Rae02} already satisfies
\cref{property:A2} and guarantees $\lambda_S=\Omega(1/\log^2 n)$ for every
cluster $S$. Applying the above bound to this hierarchy gives a cut
approximator of quality $O(\log^3 n)$.

Harrelson, Hildrum and Rao~\cite{HHR03} allowed the expansion guarantee
$\lambda_S$ to vary from cluster to cluster. In particular, they could afford a
smaller $\lambda_S$ if $S$ was much smaller than its parent. The key
observation is that the sum of the logarithms of the parent-to-child size
ratios along any root-to-leaf path telescopes to $\log n$. In our notation,
their analysis gives
\[
  \sum_{S\in P} 1/\lambda_S = O(\log^2 n\log\log n)
\]
for every root-to-leaf path $P$, and hence the same bound on the quality of the
hierarchy.

\medskip\noindent A difficulty in constructing a hierarchy consisting only of
expansion nodes is that a given cluster $S$ may admit no partition for which
\cref{property:A1} holds. To see this, suppose that $S$ has poor expansion with
respect to its boundary profile $b_S$. Since $p_S(v)\ge b_S(v)$ for every
$v\in S$, the same cut witnesses poor expansion with respect to the partition
profile $p_S$, regardless of how we partition $S$.

Harrelson et al.~\cite{HHR03} introduced the notion of a \emph{bad child event}
to address this difficulty. While trying to partition $S$, the algorithm may
find a cut $(U,W)$ of $S$ that is $(1/\phi)$-border-routable through $U$ for
some small $\phi>0$. In particular, this implies that
$\operatorname{cap}(U,W)\leq\phi\,b_S(U)$. Thus, provided that
$b_S(U)\leq b_S(W)$, the cut witnesses poor expansion of $S$ with respect to
its boundary profile.

In the event of a bad child, the algorithm revisits the partition of the parent
cluster $P$ of $S$. It refines this partition by replacing $S$ with the two
clusters $U$ and $W$. The border-routability property is exploited to ensure
that even after several such refinements, the expansion of $P$ with respect to
its updated partition profile deteriorates only by a constant factor. In the
final hierarchy every node is an expansion node.

\medskip\noindent One of the main contributions of this work is that we
partially depart from the traditional analysis via expansion nodes. Whenever a
bad child event occurs, we retain $S$ in the hierarchy as a binary node with
children $U$ and $W$. We analyze these binary nodes separately from the
expansion nodes. A key ingredient in our analysis is that the bad children
introduced into our hierarchy are, in some sense, \emph{maximally bad}. By
\cref{property:B1}, we have $\operatorname{cap}(U,W)\leq r_S b_S(U)$, whereas
\cref{property:B2} guarantees that $S$ has expansion at least $r_S/(2q)$ with
respect to its boundary profile $b_S$. Thus, provided that
$0<b_S(U)\leq b_S(W)$, the cut $(U,W)$ is within a factor of $2q$ of a sparsest
cut with respect to $b_S$.

\section{Analysis}
We now prove that the tree $T$ induced by a hierarchical decomposition
satisfying Properties A1--B2 is a congestion approximator of quality
$O(q\log n)$.

For the analysis, we slightly modify $T$. For every expansion node $S$, we
subdivide the edge connecting $S$ to its parent by introducing a new node,
called the \emph{auxiliary node} of $S$ and denoted by $\bar{S}$. It represents
the same cluster of vertices of $G$ as $S$. Thus, if $P$ is the parent of $S$,
we replace the edge $PS$ by the two edges $P\bar{S}$ and $\bar{S}S$, both of
capacity $b_S(S)$. Clearly, this subdivision does not change the quality of $T$
as a congestion approximator. In the following, we use $T$ to denote this
modified tree as well.

Fix a subset $A\subseteq V$. For a cluster $S$ and a label $a\in\{0,1\}$, we
use $S_{\neq a}:=\{v\in S:\mathbf{1}_A(v)\neq a\}$ to denote the set of
vertices in $S$ on which the indicator of $A$ disagrees with $a$. As discussed
above, it suffices to construct a feasible labeling $\ell$ of $T$ whose cost is
at most $O(q\log n)\operatorname{cap}(A,V\setminus A)$.

\paragraph{The labeling rule.}
For any cluster $S$, we call $a\in\{0,1\}$ a \emph{majority label} of $S$ if
$p_S(S_{\neq a})=\min\{p_S(A\cap S),p_S(S\setminus A)\}$.

We construct the labeling $\ell$ top-down. The root chooses a majority label.
Every other node $S$ first inherits the label of its parent. If $S$ is an
expansion node, it resets this label to a majority label. Otherwise, $S$
applies the $3/4$-rule: if $a$ is its inherited label, then $S$ keeps $a$ if
$b_S(S_{\neq a})\le 3b_S(S)/4$, and flips its label to $1-a$ otherwise.

Note that the majority label is chosen with respect to the partition profile
$p_S$, while the $3/4$-rule operates on the boundary profile $b_S$.

\bigskip\noindent In the following, we derive a bound on
$\operatorname{cost}_\ell(T)$ for the labeling $\ell$ defined above. For every
non-leaf node $S$, let $\mathcal C(S)$ denote the set of its children, and
define
\[
\operatorname{cost}_\ell(S)
:=
\sum_{J\in\mathcal C(S)}
b_J(J)\,\mathbf 1[\ell(J)\neq\ell(S)].
\]
Thus, $\operatorname{cost}_\ell(S)$ is the total labeling cost of the tree
edges connecting $S$ to its children, and
$\operatorname{cost}_\ell(T)=\sum_{S\text{ non-leaf}}\operatorname{cost}_\ell(S)$.

For a node $S$, we call $x_S:=b_S(S_{\neq\ell(S)})$ the \emph{disagreement mass
  of $S$ w.r.t. labeling $\ell$}. We assign a potential $\varphi(S):=2x_S$ to
every node $S$. With this potential we define the \emph{potential-adjusted
  cost} for a non-leaf node $S$ as
\[
\Gamma(S)
:=
\operatorname{cost}_\ell(S)
+\sum_{J\in\mathcal C(S)}\varphi(J)
-\varphi(S)\enspace.
\]
Summing $\Gamma(S)$ over all non-leaf nodes telescopes the potential terms. In
addition, the root potential is zero since $b_V(V)=0$, while the potential of
every leaf is zero since the labeling is feasible for $A$. Consequently,
\[
\operatorname{cost}_\ell(T)
=
\sum_{S\text{ non-leaf}}\Gamma(S).
\]
We will bound $\Gamma(S)$ separately depending on whether $S$ is a binary,
expansion, or auxiliary node.

\bigskip\noindent
For every non-root node $J$ with parent $S$, define
\[
x'_J:=b_J(J_{\neq\ell(S)}).
\]
Thus, $x'_J$ measures the disagreement at $J$ with respect to the label
inherited from its parent, before $J$ (possibly) flips the label.

We first record a consequence of the $3/4$-rule that will be used repeatedly.
Suppose $J$ applies the 3/4-rule (i.e., $J$ is not an expansion node). The cost
that the labeling pays for the edge connecting $J$ to its parent, together with
the potential at $J$, can be bounded in terms of $x'_J$. More precisely, we
claim that
\begin{equation}
\label{eqn:threefourthrule}
b_J(J)\mathbf{1}[\ell(J)\neq\ell(S)]+\varphi(J)
\leq 2x'_J.
\end{equation}

Indeed, if $J$ keeps the inherited label, then $\ell(J)=\ell(S)$ and
$x_J=x'_J$. Hence, the left-hand side is simply $2x'_J$. If $J$ flips its
label, then $x'_J>3b_J(J)/4$. Moreover, after the flip its disagreement mass is
$x_J=b_J(J)-x'_J$. Therefore, \( b_J(J)+2x_J =3b_J(J)-2x'_J \leq 2x'_J, \)
where the inequality follows from $x'_J>3b_J(J)/4$. 

\paragraph{Binary nodes.}
Let $S$ be a binary node, and let $U$ and $W$ be its children. Both $U$ and
$W$ inherit the label $\ell(S)$. Applying \cref{eqn:threefourthrule}
for the two child
edges gives
\[
\begin{aligned}
\Gamma(S)
&=
\operatorname{cost}_\ell(S)
+\varphi(U)+\varphi(W)-\varphi(S)\\
&=
b_U(U)\mathbf{1}[\ell(U)\neq\ell(S)]
+b_W(W)\mathbf{1}[\ell(W)\neq\ell(S)]+\varphi(U)+\varphi(W)-2x_S\\
&\le
2x'_U+2x'_W-2x_S\\
&=
2\bigl(x'_U+x'_W-x_S\bigr).
\end{aligned}
\]

\noindent
Define
\begin{equation}
\label{eqn:deltadef}
\Delta_S
:=
\operatorname{cap}(U_{\neq\ell(S)},W)
+
\operatorname{cap}(W_{\neq\ell(S)},U).
\end{equation}
The only additional disagreement counted in $x'_U+x'_W$, compared with
$x_S$, comes from edges between $U$ and $W$. Hence,
\[
x'_U+x'_W=x_S+\Delta_S.
\]
Hence,
\(
\Gamma(S)\le 2\Delta_S
\).

\paragraph{Auxiliary nodes.}
Let $\bar{S}$ be the auxiliary node associated with an expansion node $S$.
The node $\bar{S}$ has exactly one child, namely $S$. Hence,
\[
\begin{aligned}
\Gamma(\bar{S})
&=
\operatorname{cost}_\ell(\bar{S})
+\varphi(S)-\varphi(\bar{S})\\
&=
b_S(S)\mathbf{1}[\ell(S)\neq\ell(\bar{S})]
+2x_S-2x_{\bar{S}}.
\end{aligned}
\]
If $\ell(S)=\ell(\bar{S})$, then $x_S=x_{\bar{S}}$ and hence
$\Gamma(\bar{S})=0$. Otherwise, the two labels are opposite, and therefore
$x_S+x_{\bar{S}}=b_S(S)$. In this case,
\[
\begin{split}
\Gamma(\bar{S})
=b_S(S)+2x_S-2x_{\bar{S}}
=3x_S-x_{\bar{S}}
\leq 3x_S.
\end{split}
\]
Thus, in either case,
\(
\Gamma(\bar{S})\leq 3x_S
\).

\paragraph{Expansion nodes.}
Let $S$ be an expansion node, and let $\mathcal C(S)$ denote its children.
Since $S$ chooses the majority label with respect to its partition
profile $p_S$, we have
\[
p_S(S_{\neq\ell(S)})
=
\min\{p_S(A\cap S),p_S(S\setminus A)\}.
\]
Moreover, every child $J\in\mathcal C(S)$ inherits the label $\ell(S)$.
Applying \cref{eqn:threefourthrule} to every child edge gives
\[
\begin{split}
\Gamma(S)
=
\operatorname{cost}_\ell(S)
+\sum_{J\in\mathcal C(S)}\varphi(J)
-\varphi(S)
\le
2\sum_{J\in\mathcal C(S)}x'_J
-2x_S.
\end{split}
\]
By the definition of the partition profile,
\[
\sum_{J\in\mathcal C(S)}x'_J
=
\sum_{J\in\mathcal C(S)}b_J(J_{\neq\ell(S)})
=
p_S(S_{\neq\ell(S)}).
\]
Hence,
\(
\Gamma(S)
\le
2p_S(S_{\neq\ell(S)})-2x_S.
\)

\bigskip\noindent
Combining this with the bound for the auxiliary node $\bar S$ yields
\[
\begin{split}
\Gamma(\bar S)+\Gamma(S)
\le
3x_S
+2p_S(S_{\neq\ell(S)})
-2x_S
=
x_S+2p_S(S_{\neq\ell(S)})
\le
3p_S(S_{\neq\ell(S)}),
\end{split}
\]
where the last inequality uses $x_S=b_S(S_{\neq\ell(S)})\le
p_S(S_{\neq\ell(S)})$. Since, 
by \cref{property:A1} $S$ is expanding we get
\(
p_S(S_{\neq\ell(S)})
\le
\operatorname{cut}_A(S)/\lambda_S
\).
Therefore,
\(
\Gamma(\bar S)+\Gamma(S)
\le
3\operatorname{cut}_A(S)/\lambda_S.
\)

\paragraph{Summary.}
Altogether we obtain the following bound on the total cost:
\begin{equation}
\begin{split}
\label{eqn:costsummary}
\operatorname{cost}_\ell(T)
&=\quad\sum_{\mathclap{S\text{ non-leaf}}}\Gamma(S)
\leq
\quad\sum_{\mathclap{S\text{ expansion}}}
3\operatorname{cut}_A(S)/\lambda_S
+
\quad\sum_{\mathclap{S\text{ binary}}}2\Delta_S\\
&\leq
O(q\log n)\operatorname{cut}_A(V)
+
\quad\sum_{\mathclap{S\text{ binary}}}2\Delta_S,
\end{split}
\end{equation}
where the second inequality holds due to the bound on $\lambda_S$ from
\cref{property:A1} and due to \cref{property:A2}. It remains to relate 
$\sum_{S\text{ binary}}\Delta_S$ to $\operatorname{cut}_A(V)$. This is
done in the following section.

\subsection{\texorpdfstring{Bounding \mathversion{bold}$\sum_{S \text{ binary}}\Delta_S$\mathversion{normal}}
{Bounding sum{S binary}DeltaS}}
Consider a binary node $S$ with children $\U_S$ and $\W_S$, where $\U_S$ is
the smaller child. We define
\(
u_S:=b_S(\U_{S,\neq\ell(S)})
\).
Then $u_S\leq x_S$ and
$x'_{\U_S}=b_{\U_S}(\U_{S,\neq\ell(S)})\geq u_S$.
In the following, whenever the binary node $S$ is clear from the context, we
suppress the subscript $S$ and simply write $u$, $r$, $x$, $b$, $\Delta$,
$U$, and $W$.

\paragraph{Bound on \mathversion{bold}$\Delta_S$\mathversion{normal}.}
We first derive a bound on $\Delta_S$. Fix a binary node
$S=U\mathbin{\dot\cup}W$, where $U$ is the smaller child, and use the notation
introduced above.

The overall goal is to amortize $\Delta$ against cut edges. Amortizing
against $\operatorname{cut}_A(W)$, however, is problematic: a cut edge may
contribute to $\operatorname{cut}_A(W)$ at many binary nodes, since the height
of the hierarchy is not logarithmically bounded. We therefore want to
amortize against $\operatorname{cut}_A(U)$. A cut edge can contribute to
$\operatorname{cut}_A(U)$ at most $2\log n$ times, since each of its endpoints
can be contained in the smaller child at most $\log n$ times.

A cut edge between $U$ and $W$ contributes to $\Delta$ in
\cref{eqn:deltadef} exactly once. By
contrast, an edge between $U$ and $W$ that is not a cut edge contributes
either zero or twice to the two terms defining $\Delta$. Hence, we can
account for all non-cut edges by twice the contribution from
$\operatorname{cap}(U_{\neq\ell(S)},W)$, while paying once for the cut edges.
This gives
\begin{equation}
\label{eqn:deltabound}
\begin{split}
\Delta
&=\operatorname{cap}(U_{\neq\ell(S)},W)
 +\operatorname{cap}(W_{\neq\ell(S)},U)\\
&\leq
2\operatorname{cap}(U_{\neq\ell(S)},W)
+\operatorname{cap}_{\delta(A)\cap E[U,W]}(U)\\
&\leq 4\operatorname{cap}(U_{\neq\ell(S)},U_{=\ell(S)})+2rb(U_{\neq\ell(S)})+\operatorname{cap}_{\delta(A)\cap E[U,W]}(U)\\
&\leq
2ru+2\operatorname{cut}_A(U)\enspace.
\end{split}
\end{equation}
Here, the second inequality follows by applying
\( \operatorname{cap}(Z,W) \le 2\operatorname{cap}(Z,U\setminus Z)+rb(Z) \)
with $Z=\U_{\neq\ell(S)}$ (\cref{property:B1}). Every cut edge of $A$ with both
endpoints in $U$ is counted twice by $\operatorname{cut}_A(U)$, while every cut
edge of $A$ leaving $U$ is counted once. This gives the last inequality. Since
we can amortize against $\operatorname{cut}_A(U)$, the only problematic term in
\cref{eqn:deltabound} is $ru$.

\paragraph{The Potential.}
We next introduce a nonnegative potential $\Phi_S$ for every node $S$ of
$T$. Its purpose is to pay for the remaining term $2r_Su_S$. More
precisely, for every binary node $S$ with children $\U_S,\W_S$, we will prove an
inequality of the form
\begin{equation}
\label{eqn:desiredpotentialdrop}
2r_Su_S+\Phi_{\U_S}+\Phi_{\W_S}
\le \Phi_S+O(q\operatorname{cut}_A(\U_S))\enspace.
\end{equation}
The term on the right can be amortized against cut edges as explained above.

Now let $\mathcal C$ be a maximal connected component of binary nodes in the
tree, and let $R$ denote the root of $\mathcal C$. When summing the above 
inequality over $S\in\mathcal C$, all potentials corresponding to nodes
internal to $\mathcal C$ cancel. As all potentials are nonnegative, the
potentials at leaves of the component can be discarded. Hence
\begin{equation}
\label{eqn:binarycomponent}
\sum_{S\in\mathcal C}2r_Su_S
\le \Phi_R
+O\Big(
q\sum_{S\in\mathcal C}\operatorname{cut}_A(\U_S)
\Big)\enspace.
\end{equation}
This will serve as a key inequality for deriving a bound on the total tree
cost. 

\bigskip\noindent
Fix a sufficiently large absolute constant $\kappa_\alpha$. 
For every node $S$, set
$\eta_S := \kappa_\alpha q\cdot\operatorname{cut}_A(S)$ and define its potential by
$\Phi_S := P(x_S,\eta_S)$, where
\[
P(x,\eta)
:=
\begin{cases}
\eta\ln(1+x/\eta), & \eta>0,\\
0, & \eta=0.
\end{cases}
\]
The function $P$ fulfills the following basic properties.
\begin{claim}
For all $x,\eta\ge 0$, the function $P$ satisfies:
\begin{enumerate}
    \item $0\le P(x,\eta)\le x$.
    \item $P$ is monotonously increasing in both arguments.
    \item $P$ is $1$-Lipschitz in its first argument. In particular, for every
    $k\ge 0$,
    \(
    P(x+k,\eta)\le P(x,\eta)+k.
    \)
\end{enumerate}
\end{claim}

\begin{proof}
All statements are trivial if $\eta=0$. Therefore we assume $\eta>0$ in the following.
\begin{enumerate}
    \item Non-negativity is immediate. The upper bound follows from
    $1+x/\eta\le e^{x/\eta}$.

    \item Monotonicity in the first argument follows directly from the
    monotonicity of the logarithm. For the second argument, observe that
    for $\eta>0$
    \[
    \tfrac{\partial P}{\partial\eta}(x,\eta)
    =
    \ln\big(1+\tfrac{x}{\eta}\big)
    -\tfrac{x}{\eta+x}
    \ge 0,
    \]
    where we used
    \(
    \ln(1+t)
    =
    \int_0^t\frac{1}{1+s}\,ds
    \ge
    \frac{t}{1+t}
    \).

    \item For $\eta>0$ we have
    \(
    0\le
    \tfrac{\partial P}{\partial x}(x,\eta)
    =
    \tfrac{\eta}{\eta+x}
    \le 1.
    \)
    Hence $P$ is $1$-Lipschitz in its first argument.\qedhere
\end{enumerate}
\end{proof}

\paragraph{Bounding \mathversion{bold}$r\cdot u$\mathversion{normal}.}
The remaining term $2ru$ will be handled using the potential. The argument
has three steps. First, we show that
\begin{equation}
\label{eqn:rubound}
ru \le c\,\frac{\eta u}{\eta+x},
\end{equation}
where $c$ is an arbitrarily small constant depending on the choice of constants
$\kappa_r$ and $\kappa_\alpha$. Second, we relate $\eta u/(\eta+x)$ to the
potential drop. More precisely, we will show that
\begin{equation}
\label{eqn:boundpotentialdrop}
\frac{\eta u}{\eta+x}
\le
3\bigl(
\Phi_S-\Phi_{U}-\Phi_{W}+\Delta
\bigr)
+O(q\operatorname{cut}_A(U)).
\end{equation}
Together with \cref{eqn:rubound}, this gives
\begin{equation*}
\begin{split}
2ru
&\le 6c\bigl(\Phi_S-\Phi_{U}-\Phi_{W}+\Delta\bigr)
+O(q\operatorname{cut}_A(U))\\
&\le 6c\bigl(\Phi_S-\Phi_{U}-\Phi_{W}\bigr)
+12c\cdot ru+O(q\operatorname{cut}_A(U))\enspace,
\end{split}
\end{equation*}
where we used \cref{eqn:deltabound} for the last step.
Since $c$ can be made arbitrarily small, we may choose it as $1/12$,
which then gives \cref{eqn:desiredpotentialdrop}.

In the following we establish \cref{eqn:rubound} and
\cref{eqn:boundpotentialdrop}. For this we need the following bound on
$r_Su_S$.

\begin{claim}
\label{claim:rubound}
For every binary node $S$,
\(
r_Su_S\leq r_Sx_S\leq 3\eta_S/\kappa_\alpha
\).
\end{claim}

\begin{proof}
Fix a binary node $S$ and drop the subscript $S$ in the following notation.
Recall that $x=b(S_{\neq\ell(S)})$. Depending on the label $\ell(S)$, the set
$S_{\neq\ell(S)}$ is either $S\cap A$ or $S\setminus A$. By the labeling rule,
we have
\(
x\leq 3\min\{b(S\cap A),b(S\setminus A)\}
\), as otherwise, we would flip the label of $S$.
Moreover, by \cref{property:B2},
\[
\operatorname{cut}_A(S)
\geq
r\min\{b(S\cap A),b(S\setminus A)\}/q.
\]
Combining these inequalities gives
\(
ru
\leq rx
\leq 3q\operatorname{cut}_A(S)
={3\eta}/{\kappa_\alpha}.
\)
\end{proof}

\noindent
The following lemma gives \cref{eqn:rubound}.
\begin{lemma}
For every absolute constant $c>0$, by choosing $\kappa_r$ and
$\kappa_\alpha$ sufficiently large, every binary node $S$ with
$\eta_S+x_S>0$ satisfies
\[
r_Su_S
\le
c\,\frac{\eta_Su_S}{\eta_S+x_S}.
\]
\end{lemma}

\noindent
Note that $\eta_S+x_S=0$ implies $x_S=0$ and $u_S=0$, and consequently
$r_Su_S=0$.

\begin{proof}
Fix a binary node $S$. 
If $\eta=0$, then $ru\le rx\le 0$ by Claim~\ref{claim:rubound}, and the lemma
holds. Otherwise,
\[
ru
=
\Big(
\frac{r\eta+rx}{\eta}
\Big)
\frac{\eta u}{\eta+x}
\le
\Big(
r+\frac{3}{\kappa_\alpha}
\Big)
\frac{\eta u}{\eta+x}
\le
\Big(
\frac{1}{\kappa_r}+\frac{3}{\kappa_\alpha}
\Big)
\frac{\eta u}{\eta+x},
\]
where the first inequality follows from Claim~\ref{claim:rubound} and the second
from $r\le 1/\kappa_r$. Thus, choosing
$\kappa_r\ge 2/c$ and $\kappa_\alpha\ge 6/c$ proves the lemma.
\end{proof}

\noindent
For \cref{eqn:boundpotentialdrop} we need the following auxiliary lemma.
\begin{lemma}
\label{lem:helper}
Let $x_1,x_2,\eta_1,\eta_2\ge 0$, with
$x=x_1+x_2$, $\eta=\eta_1+\eta_2$, and $\eta+x>0$. Then
\[
P(x,\eta)-P(x_1,\eta_1)-P(x_2,\eta_2)
\ge
\frac{\eta x_1}{2(\eta+x)}-\eta_1.
\]
\end{lemma}

\begin{proof}
If $\eta=0$, then $\eta_1=\eta_2=0$. Hence all three potentials vanish, and
the claimed inequality is immediate.
Assume now that $\eta>0$. Expanding the definition of $P$, we obtain
\begin{equation*}
\begin{split}
P(x,\eta)-P(x_1,\eta_1)-P(x_2,\eta_2)
&=
\eta\ln\tfrac{\eta+x}{\eta}
-\eta_1\ln\tfrac{\eta_1+x_1}{\eta_1}
-\eta_2\ln\tfrac{\eta_2+x_2}{\eta_2}\\
&=
\eta_1\ln
\tfrac{\eta_1(\eta+x)}
     {\eta(\eta_1+x_1)}
+
\eta_2\ln
\tfrac{\eta_2(\eta+x)}
     {\eta(\eta_2+x_2)}.
\end{split}
\end{equation*}
\noindent
We use the elementary inequalities
\(
s\ln\tfrac{s}{t}\ge -\tfrac{t}{2}\)
and 
\(
s\ln\tfrac{s}{t}\ge s-t
\).
For the first logarithmic term, we apply the first inequality with
$s=\eta_1$ and
$t=\eta(\eta_1+x_1)/(\eta+x)$. For the second logarithmic term, we apply the
second inequality with $s=\eta_2$ and
$t=\eta(\eta_2+x_2)/(\eta+x)$. This yields
\[
\begin{split}
P(x,\eta)-P(x_1,\eta_1)-P(x_2,\eta_2)
\ge
-\frac{\eta(\eta_1+x_1)}{2(\eta+x)}
+\eta_2
-\frac{\eta(\eta_2+x_2)}{\eta+x}.
\end{split}
\]
\noindent
Since $x=x_1+x_2$ and $\eta=\eta_1+\eta_2$,
\[
\frac{\eta(\eta_1+x_1)}{\eta+x}
+
\frac{\eta(\eta_2+x_2)}{\eta+x}
=
\eta.
\]
Therefore the preceding expression equals
\[
\frac{\eta(\eta_1+x_1)}{2(\eta+x)}-\eta_1
\ge
\frac{\eta x_1}{2(\eta+x)}-\eta_1,
\]
which proves the claim.
\end{proof}

\noindent
The following lemma gives \cref{eqn:boundpotentialdrop}.
\begin{lemma}
Assume $\kappa_\alpha\ge 16$.
For every binary node $S$ with $\eta_S+x_S>0$,
\[
\frac{\eta_Su_S}{\eta_S+x_S}
\le
3\bigl(
\Phi_S-\Phi_{\U_S}-\Phi_{\W_S}+\Delta_S
\bigr)
+O(q\operatorname{cut}_A(\U_S))\enspace.
\]
\end{lemma}

\begin{proof}
Fix a binary node $S$ with children $U$ and $W$. We first estimate the
potential change $\Phi_S-\Phi_U-\Phi_W$. Recall that the function
$P(x,\eta)$ is non-negative, non-decreasing in both its arguments,
$1$-Lipschitz in its first argument, and fulfills $P(x,\eta)\le x$. We obtain
\def\XX{\hphantom{\rule{1pt}{1.2em}}}
\begin{equation*}
\begin{aligned}
\Phi_S&-\Phi_U-\Phi_W&\\
&=P(x,\eta)-P(x_U,\eta_U)-P(x_W,\eta_W)\XX
\qquad&\qquad\qquad& \text{by definition,}\\[4pt]
&\ge P(x,\eta)-P(x'_U,\eta_U)-P(x'_W,\eta_W)\XX
&& x_U\le x'_U,\ x_W\le x'_W,\\[4pt]
&\ge P(x+\Delta,\eta)-P(x'_U,\eta_U)
      -P(x'_W,\eta_W)-\Delta\XX
&& \text{since $P$ is $1$-Lipschitz,}\\[4pt]
&\ge \frac{\eta x'_U}{2(\eta+x+\Delta)}-\eta_U-\Delta\XX
&& \text{by \cref{lem:helper},}\\[4pt]
&\ge \frac{\eta u}{2(\eta+x+\Delta)}-\eta_U-\Delta\XX
&& \text{since }x'_U\ge u.
\end{aligned}
\end{equation*}
Here the application of \cref{lem:helper} uses
$x'_U+x'_W=x+\Delta$ and
$\eta=\eta_U+\eta_W$.

It remains to remove $\Delta$ from the denominator. Combining
\cref{eqn:deltabound} with Claim~\ref{claim:rubound}, we get
\[
\Delta
\le 2ru+2\operatorname{cut}_A(U)
\le {6\eta}/{\kappa_\alpha}
   +2\operatorname{cut}_A(S)
\le {8\eta}/{\kappa_\alpha}\enspace.
\]
Thus, for $\kappa_\alpha\ge16$, we have $\Delta\le\eta/2$, and consequently
$\eta+x+\Delta\le3(\eta+x)/2$. Hence, our bound on the potential drop
becomes
\[
\Phi_S-\Phi_U-\Phi_W
\ge
\frac{\eta u}{2(\eta+x+\Delta)}-\eta_U-\Delta
\ge
\frac{\eta u}{3(\eta+x)}-\eta_U-\Delta\enspace.
\]
Rearranging and using
$\eta_U=\kappa_\alpha q\operatorname{cut}_A(U)$ yields
\[
\frac{\eta u}{\eta+x}
\le
3\bigl(\Phi_S-\Phi_U-\Phi_W+\Delta\bigr)
+3\kappa_\alpha q\operatorname{cut}_A(U)
=
3\bigl(\Phi_S-\Phi_U-\Phi_W+\Delta\bigr)
+O(q\operatorname{cut}_A(U))\enspace,
\]
as desired.
\end{proof}

\begin{theorem}
The tree $T$ is a congestion approximator of quality $O(q\log n)$.
\end{theorem}

\begin{proof}
Fix $A\subseteq V$. We have
\def\XX{\hphantom{\rule{1pt}{1.2em}}}
\begin{equation*}
\begin{aligned}
&\operatorname{cost}_\ell(T)\\
&\quad\le
O(q\log n)\operatorname{cut}_A(V)
+
\sum_{S\text{ binary}}2\Delta_S
\XX
&& \text{by \cref{eqn:costsummary}}\\[4pt]
&\quad\le
O(q\log n)\operatorname{cut}_A(V)
+
\sum_{S\text{ binary}}(4r_Su_S+4\operatorname{cut}_A(\U_S))
\XX
&& \text{by \cref{eqn:deltabound}}\\[4pt]
&\quad\le
O(q\log n)\operatorname{cut}_A(V)
+
\sum_R2\Phi_R
+
\sum_{S\text{ binary}}O\bigl(q\operatorname{cut}_A(\U_S)\bigr)
\XX
&& \text{by \cref{eqn:binarycomponent}}\\[4pt]
&\quad\le
O(q\log n)\operatorname{cut}_A(V)
+
\sum_R2x_R
+
\sum_{S\text{ binary}}O\bigl(q\operatorname{cut}_A(\U_S)\bigr)
\XX
&& \text{since $\Phi_R\le x_R$,}\\[4pt]
&\quad\overset{\smash{\mathclap{(\star)}}}{\le}
O(q\log n)\operatorname{cut}_A(V)\\[4pt]
&\quad=
O(q\log n)\operatorname{cap}(A,V\setminus A)
\XX
&& \text{$\operatorname{cut}_A(V)
=2\operatorname{cap}(A,V\setminus A)$.}
\end{aligned}
\end{equation*}
Here, the marked inequality uses
\(
\sum_{S\text{ binary}}
O\bigl(q\operatorname{cut}_A(\U_S)\bigr)
\le
O(q\log n)\operatorname{cut}_A(V),
\)
which holds because $\U_S$ is always the smaller child. 
In addition, the marked inequality uses
\(
\sum_Rx_R = O(q\log n)\operatorname{cut}_A(V), \) where $R$ ranges over the
roots of the maximal connected components of binary nodes. To see this observe
that, apart from the root of $T$, whose disagreement mass $x_R$ is zero anyway,
every such $R$ is a child of an expansion node $S$. For a fixed expansion node
$S$, its children fulfill
\[
\sum_{J\in\mathcal C(S)}x_J
\le
\sum_{J\in\mathcal C(S)}x'_J
=
p_S(S_{\neq\ell(S)})
\le
{\operatorname{cap}(A\cap S,S\setminus A)}/{\lambda_S},
\]
where the last inequality follows from \cref{property:A1}. Summing over all
expansion nodes and using \cref{property:A2} therefore gives
\(
\sum_Rx_R
=
O(q\log n)\operatorname{cut}_A(V).
\)
Since $\operatorname{mincut}_T(A)\le\operatorname{cost}_\ell(T)$ for every
feasible labeling, the result follows.
\end{proof}

\section{Construction}
\label{sec:algo}
To construct the hierarchical decomposition described in \Cref{sec:decomp}, we
will repeatedly use the \algPC{} algorithm framework of \cite{HMR26a} to
construct the tree $T$.

\def\cap{\operatorname{cap}}

\begin{lemma} [\algPC{} in \cite{HMR26a}]\label{alg:part-cluster} 
We are given a graph $G=(V,E)$ with $m$ edges, a subset $S\subseteq V$, a
partition $\X$ of $S$ with $z:=\max_{X\in\X}|X|$, and an expansion parameter
$\phi$ with $0<\phi\le 1/4$. There is a randomized algorithm
\algPC{}$(G,S,\X,\phi)$ that returns a (possibly empty) subset $U \subset S$
with $|U| \le |S|/2$ and a new partition $\Y$ of $S$ with $U\in\Y$ (if
$U\neq\emptyset$) and $|Y|\le\max\{z,|S|/2\}$ for all $Y\in\Y$.
Furthermore,
\begin{enumerate}
  \item the cut $E(U,S\setminus U)$ is $1/\phi$-border routable through $U$
    with congestion $2$, whp.~and\ \label[property]{prop:partition:border-routable}
      \item \textbf{either}
    $\cap_{\partial \Y}(U) \ge \tau \cdot \cap_{\partial \Y}(S)$ 
     and $\cap_{\partial\Y}(S)\le \cap_{\partial\X}(S)+2\capc(U,S\setminus U)$ 
     \hfill\linebreak\textbf{or} $G[S \setminus U]$ is
    $\phi/q$-expanding w.r.t.\ $\cap_{\partial \mathcal{Y}}$,
     w.h.p.\label[property]{prop:partition:expansion}
  \end{enumerate}
where $\tau = 1/\polylog(n)$, $\bar{q}$ is the approximation of a sparsest cut algorithm and $q = O(\bar{q})$.
If the running time of a sparsest cut oracle on an $m$ edge graph is $T_{SC}(m)$, the running time of \algPC{} is $\tO(T_{SC}(m))$.
\end{lemma}

Now we present the algorithm \algSC{}$(G, S, \X)$ that takes as input a graph
$G = (V, E, c)$, a subset $S\subseteq V$. The algorithm outputs a partial
hierarchical decomposition of $S$ into a partial tree $\cT_S$ of expansion
nodes and binary nodes satisfying the properties described in
\Cref{sec:decomp}. This means that every binary node $B$ must have an
associated value $r_B$ that satisfies \Cref{property:B1,property:B2}. The tree
$\cT_S$ may have leaves that are not singletons. The algorithm uses \algPC{} as
a subroutine.
We give the details of \algSC{}.

\paragraph*{Algorithm \algSC{}$(G, S)$:} \label{alg:split-cluster}
\begin{itemize}
\item \textbf{Initialize the tree.} Initialize a partial tree $\cT_S$ with a
single leaf $S$.
\item \textbf{Preprocessing connected components.} Set the current cluster
$C\gets S$. Run an algorithm for computing connected components of $G[C]$ (e.g.
BFS or DFS). While there are more than one connected components of $G[C]$: let
$X$ be any connected component with $|X| \le |C\setminus X|$; create a binary
node of $C$ with child nodes for $X$ and $C\setminus X$ with $r_C = 0$, and
afterwards set $C\gets C\setminus X$. Return immediately if the final $C$ is a
singleton.
\item \textbf{Set up.} Initialize a singleton partition
$\X \gets \{\{v\}:v\in C\}$, and set an initial expansion parameter variable
$\phi \gets 1/(2M)$ where $M$ is the sum of all capacities in the graph.
\item \textbf{While} $\phi \le \min\{1/\kappa_r, 1/4\}$:
    \begin{enumerate}
    \item \textbf{Partition $C$.} Set $(U, \Y) \gets \algPC{}(G,C, \X, \phi)$
    and $W \gets C\setminus U$.
    \item \textbf{Create binary node.} If $U\neq \varnothing$, turn the node
    corresponding to $C$ in $\cT_S$ into a binary node with child clusters $U$
    and $W$, and set $r_C \gets \phi$.
    \item \textbf{Return early if balanced.} If 
    $\cap_{\partial \Y}(U) \ge \tau \cdot \cap_{\partial \Y}(C)$ and
    $\cap_{\partial\Y}(C)\le \cap_{\partial\X}(C)+2\capc(U,C\setminus U)$, then
    return $\cT_S$.
    \item \textbf{Continue on the large side.} Set
    $\X\gets \Y \setminus \{U\}$, $C\gets W$, and $\phi \gets 2\phi$. This
    happens even if $U$ is empty: $C$ does not change, the tentative partition
    is updated as $\X \gets \Y$ and $\phi$ doubles.
    \end{enumerate}
    \item \textbf{Expansion node on loop termination.} Introduce an expansion
    node for $C$ with a child $X$ for each $X\in\X$. Return the partial tree of
    $\cT_S$ that was built.
\end{itemize}

\noindent
We now can describe the algorithm to construct the entire hierarchical decomposition.
\paragraph{Algorithm $\algCH(G)$} \label{alg:construct-hierarchy}
\begin{itemize}
    \item  \textbf{Initialize} a tree $\cT$ with a single leaf node $V$
    \item \textbf{While} there is a non-singleton leaf $S$ in $\cT$:
    \begin{itemize}
    \item \textbf{Construct} the tree $\cT_S\gets \algSC(G, S)$ and
    \textbf{replace} the leaf $S$ with the partial subtree $\cT_S$.
    \end{itemize}
\end{itemize}

\subsection{Correctness}
It is easy to see that $\algCH(G)$ terminates in polynomial number of iterations,
as each call to \algSC{} is guaranteed to produce a nontrivial tree,
\textit{i.e.,} it will make at least one split to a non-singleton leaf. The
correctness of \algCH{} then depends on the whether the nodes created by
\algSC{} satisfy the properties of expansion and binary nodes described in
\Cref{sec:decomp}.

\paragraph*{Expansion nodes.}
We first verify the properties of expansion nodes created by \algSC{}. 
Expansion nodes are only created on termination of the while loop.
At this point, the current cluster $C$ is 
$\phi/q$-expanding w.r.t.\ $\cap_{\partial \Y}$
for $\phi=\Theta(1)$. Thus \Cref{property:A1} is immediate.
To see that \cref{property:A2} holds, consider a call
to \algSC{}$(G,S)$ that creates an expansion node $C$.
By \cref{lem:mainruntime:singletonhalve}, every child
of $C$ has size at most $|S|/2$. Consequently, any
expansion node below $C$ is created by a call to
\algSC{} on a set of size at most $|S|/2$.
Since each call creates at most one expansion node,
every root-to-leaf path contains at most $O(\log n)$
expansion nodes.

\paragraph*{Binary nodes.}
It remains to verify the properties of binary nodes created by \algSC{}. Binary
nodes created by $G[S]$ being disconnected trivially satisfy both
\Cref{property:B1} and \ref{property:B2} for $r_S = 0$. Suppose that
$(U, \Y) \gets \algPC(G, C, \X,\bar\phi)$ in \algSC{} resulted in a nonempty
$U$. \algPC{} guarantees that the cut $E(U, C\setminus U)$ is
$1/\bar\phi$-border-routable. Setting $r_S = \bar\phi$ ensures
\Cref{property:B1}. The next lemma ensures that \Cref{property:B2} also holds
for this value of $r_S$.

\begin{lemma}[Loop invariant]
At the start of the while loop $G[C]$ is $\phi/(2q)$-expanding w.r.t.\ 
$\cap_{\partial \X}$. 
\end{lemma}
\begin{proof}
The loop invariant is true before entering the loop for the first time by our
choice of $\phi$: any induced connected subgraph $G[C]$ of $G$ is at least 
$1/2M$-expanding w.r.t.\ $\cap_{\partial \mathcal{X}}=\cap_E$.
This is also true after any call to
$(U,\Y)\gets \algPC{}(G,C,\X, \phi)$ as $G[C\setminus U]$ is guaranteed to be
$\phi/q$-expanding w.r.t.\ $\cap_{\partial \Y}$ (unless we return early),
after which we set $C\gets S\setminus U$, $\X\gets \Y\setminus \{U\}$ and $\phi
\gets 2\phi$. This ensures that the loop invariant holds at the start of the 
next iteration.
\end{proof}

\subsection{Running time analysis}
We remark that if we do not need to achieve polynomial running time, we can use
an exact sparsest cut algorithm with $\bar{q}=1$.

If we want to an efficient running time, we have to more carefully analyze the
partial tree output by \algSC{}. This is encapsulated by the following lemma.

\begin{lemma} \label{lem:mainruntime}
The following holds about the tree $\cT$ constructed by $\algCH(G)$:
\begin{enumerate}[label=(\Alph*), ref=\thelemma(\Alph*)]
    \item \label[lemma]{lem:mainruntime:singletonhalve}
    For every call $\cT_S \gets \algSC(G,S)$, each leaf $X$ of $\cT_S$
    satisfies $|X| \le |S|/2$, except possibly one leaf if it returns early.
    \hrnote{one leaf?}
    \item  \label[lemma]{lem:mainruntime:earlyreturn}
    If a call to \algSC{} on $S$ returns early, and the last created leaves were $U$ and $W$, then $\capc(W, V\setminus W) \le (1-\tau/2)\cdot \capc(S, V\setminus S)$.
    \item  \label[lemma]{lem:mainruntime:numPCcalls}
    Each call to \algSC{} makes at most $O(\log M)$ calls to \algPC{}.
\end{enumerate} 
\end{lemma}
\begin{proof}
During \algSC{}$(G,S)$, any set $U$ that is split off when we construct a
binary node for the current cluster $C$ is of size at most $|C|/2\le|S|/2$ as
it is the smaller side. Also any set $X\in\mathcal{X}$ fulfills $|X|\le |S|/2$:
it holds for the initial singleton sets and whenever we change the partition we
guarantee that
$|X_{\operatorname{new}}|\le\max\{\max_{X\in\mathcal{X}_{\operatorname{old}}}|X|,|S|/2\}$
holds for any new set $X_{\operatorname{new}}$.

Therefore the only leaf cluster that may not fulfill the size bound is a
cluster $W=C\setminus U$ that is the larger child of a binary node (when we
return early). This proves (A).

Next we prove (B). 
First observe that all clusters on which \algSC{} is called are either the initial cluster $S$ or a cluster that is the larger child $W$ of its parent $C$ and $C$ is a binary node. Let $U = C \setminus W$. By $1/\phi$-border-routability guaranteed by \algSC{} it follows that 
\[\capc(U, W) \le \phi \capc(U, V\setminus C) \le \phi \capc(U, V\setminus U).\]
Since $C = U\uplus W$,  the simple cut identity and substitution gives
\begin{align*}
\capc(W, V\setminus W) 
&= \capc(C, V\setminus C) -\capc(U,V\setminus U) + 2\capc(U, W) \\
&\le  \capc(C, V\setminus C) - (1-2\phi)  \cdot \capc(U, V\setminus U) \\
&\le  \capc(C, V\setminus C)
\end{align*}
Note that this holds for any larger child $W$ of a binary node $C$. As \algPC{}
is only ever called on the larger child of a binary node, it follows
inductively that $\capc(W, V\setminus W) \le \capc(S, V \setminus S)$.
Now let $C$ be the last iteration of the loop of \algSC{} that created the
binary node with $U$ and $W$ and let $\Y$ be the partition returned by the last
call to \algPC{}.

Since $U\in \Y$, we have that: 
\[\capc(U, V\setminus U) = \cap_{\partial \Y}(U) \ge \tau \cap_{\partial \Y}(C)\ge \tau \capc(C, V\setminus C).\]
Finally, combined with the above observations we get
\begin{align*}
\capc(W, V\setminus W) 
&\le  \capc(C, V\setminus C) - (1-2\phi)  \cdot \capc(U, V\setminus U) \\
&\le  \capc(C, V\setminus C) - (1-2\phi)\tau \cdot \capc(C, V\setminus C) \\
&\le  (1-(1-2\phi)\tau) \cdot  \capc(C, V\setminus C) \\
&\le  (1-\tau/2) \cdot  \capc(C, V\setminus C) \\
&\le  (1-\tau/2) \cdot  \capc(S, V\setminus S)
\end{align*}
The last inequality used $\phi \le 1/4$ and the fact that $C$ must be the
larger child of its parent. 

Finally, (C) holds because $\phi$ starts at $1/(2M)$ and doubles each iteration
of the loop until it is constant, and at most one call to \algPC{} is made in
every iteration of the loop of \algSC{}.
\end{proof}

Now we can prove the main running time result.
\begin{lemma}
Let $T_{PC}(m_S)$ denote the running time 
of \algPC{} on a subset $S\subset V$ with $m_S$
edges. The running time of \algCH{} on a graph $G$ with $m$ edges
is $\OO(m+T_{PC}(m))$.
\end{lemma}
\begin{proof}
It suffices to bound the total number of edges involved in calls to \algPC{}
throughout \algCH{}. By \Cref{lem:mainruntime:singletonhalve} and
\Cref{lem:mainruntime:earlyreturn}, either the boundary of the component
decreases by a factor of $(1-\tau/2)$, or the size of the component halves.
Since the boundary of a component is at most $M$, then the size of the
component must halve after $O(\log M/\tau) = O(\polylog n)$ calls to \algSC{}.
The size of a component a vertex is in can halve at most $O(\log n)$ times.
This means that the total size of $G[S]$ for all calls to $\algSC(G,S)$ is at
most $\OO(m)$. By \Cref{lem:mainruntime:numPCcalls}, each call to
\algSC{}$(G,S)$ calls \algPC{} at most $O(\log M)$ times. This means that the
total number of edges passed to \algPC{} is also at most $\OO(m)$, and by
\cref{alg:part-cluster} the total running time is $\OO(m+T_{PC}(m))$. The lemma
follows since \algSC{} uses a linear time algorithm is to find connected
components, which adds at most $\OO(m)$ overhead.
\end{proof}

\subsection*{Acknowledgements}
    This project has received funding from the Deutsche Forschungsgemeinschaft
(DFG, German Research Foundation) – 498605858.

    This research was supported by the European Research Council (ERC) under the European Union's Horizon 2020 research and innovation programme (Grant agreement No.\ 101019564), and the Austrian Science Fund (FWF) under grant \href{https://www.doi.org/10.55776/Z422}{DOI 10.55776/Z422} and \href{https://www.doi.org/10.55776/I5982}{DOI~10.55776/I5982}.
    \begin{minipage}[t]{5cm}%
    \vspace{0pt}%
    \includegraphics[width=5cm]{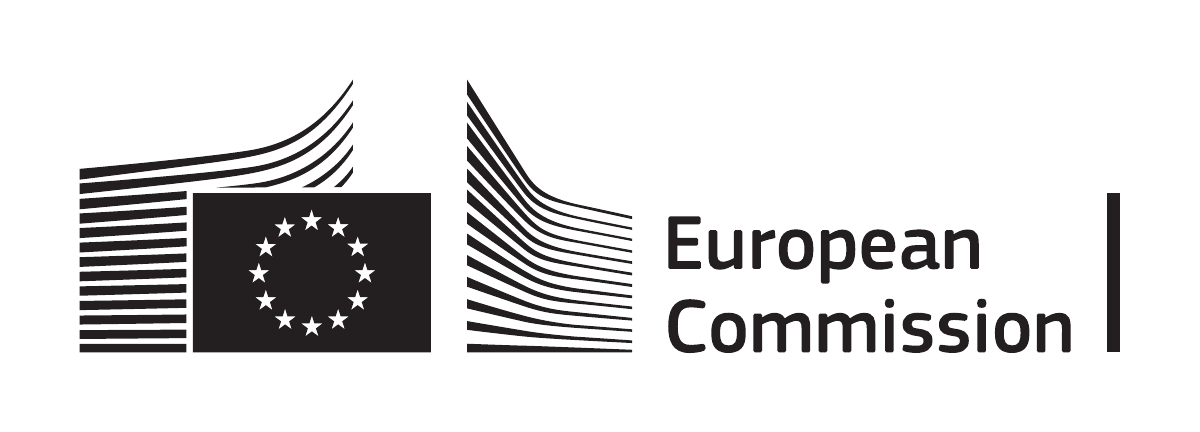}%
    \end{minipage}

  \medskip
  \noindent For open access purposes, the authors have applied a CC BY public
  copyright license to any author-accepted manuscript version arising from this
  submission. Views and opinions expressed are however those of the authors
  only and do not necessarily reflect those of the European Union or the
  European Research Council Executive Agency. Neither the European Union nor
  the granting authority can be held responsible for them.

\bibliographystyle{alpha}
\bibliography{references}

\end{document}